\documentclass{aastex701}

\usepackage{amsmath}

\newcommand{\Msun}{M_\odot}

\defcitealias{iso389-3}{ISO 2016}

\begin{document}

\title{Could You Hear a Compact-Binary Merger? An Audibility Map}

\author[0000-0001-5474-2649,gname=Andrew,sname=Steinmetz]{Andrew J. Steinmetz}
\affiliation{School of Physics, Georgia Institute of Technology, Atlanta, GA 30332, USA}
\email[show]{ajsteinmetz@gatech.edu}

\begin{abstract}
A gravitational wave (GW) can vibrate the inner ear directly via bone conduction (BC), without air to carry sound. I compare the GW tidal acceleration of the inner ear with the human BC hearing threshold, and map the distance and duration over which optimally oriented equal-mass binaries of 2--2000\,$\Msun$ would be audible. The black-hole merger GW150914 would be audible out to about 0.7\,au and the neutron-star merger GW170817 to about 0.9\,au; black-hole binaries of roughly 2--70\,$\Msun$ reach an estimated 0.5--4\,au. At these distances every merger is a click shorter than 0.1\,s. Closer in, light binaries become rising inspiral chirps, lasting about a second within $10^{-3}$\,au. Mergers above $\sim$1200\,$\Msun$ are infrasonic.
\end{abstract}

\keywords{\uat{Compact binary stars}{283} --- \uat{Gravitational wave sources}{677} --- \uat{Gravitational waves}{678} --- \uat{Neutron stars}{1108} --- \uat{Stellar mass black holes}{1611}}

\section{Introduction}

Gravitational waves (GW) detected so far reach Earth with strains of order $10^{-21}$ \citep{abbott2016,abbott2017}, and it has been speculated that a close observer could hear a merger \citep{levin2016}. \citet{wolfe2019} noted that the energy flux of GW150914 ($\sim$\,20\,mW\,m$^{-2}$, from 410\,Mpc away) on Earth would be loud (about 103\,dB) if it arrived as sound, yet the deformation it produced across an ear was only about $10^{-23}$\,m. \citet{lincoln2016} wrote that GW150914, if 1\,au from Earth, would have been readily audible from pressure differential. However, GWs preserve volume (to first order), so sound generation in open air is suppressed. Instead, I consider matter response at shear stiffness boundaries \citep{dyson1969} within the ear.

\begin{figure}[ht!]
\centering
\includegraphics[width=\textwidth]{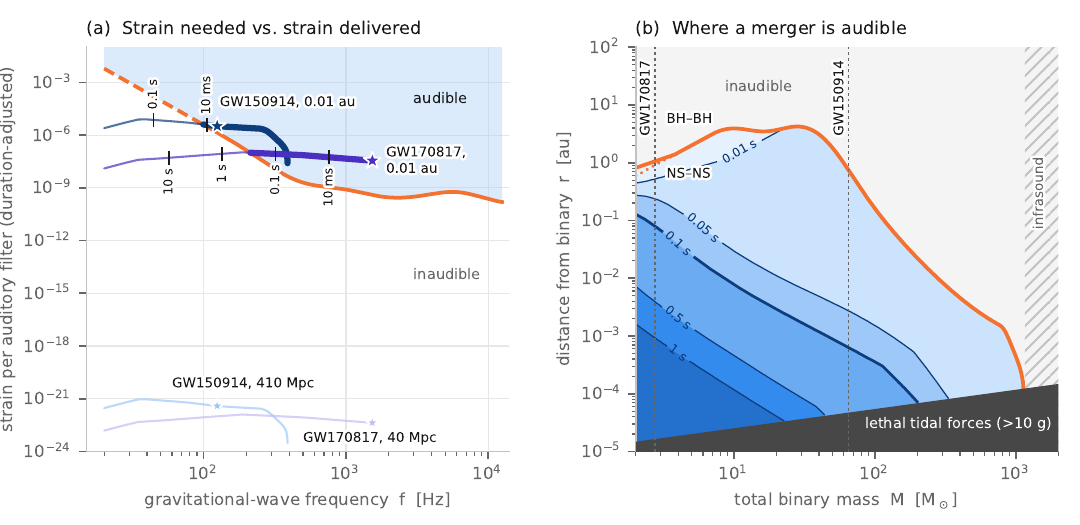}
\caption{(a) Strain per auditory filter vs.\ GW frequency. Shaded: strain above threshold for cochlear drive, Eq.~(\ref{eq:hth}), dashed where extrapolated $<125$\,Hz. Tracks: duration-scaled Eq.~(\ref{eq:phenomA}) signals for GW150914 and GW170817-like binaries at observed distances and at 0.01\,au; a track is audible where it lies above the threshold (thick segments); ticks mark time before merger, and stars mark the merger at $f_{\rm merg}$ (contact for GW170817). (b) Audibility of an equal-mass binary vs.\ total mass and observer distance. Shading: time audible, with lines from 0.01 to 1\,s. Orange curve: black-hole binaries; dotted orange curve: neutron-star binaries below $4.1\,\Msun$. Hatched: infrasonic signal below 20\,Hz. Dark gray: lethal binary tides $>10\,g$ across a 2\,m body.
\label{fig:map}}
\end{figure}

\citet{motohashi2023} described a Newtonian tidal picture of GWs acting on the human body and the Earth, with thresholds for damage. As in Feynman's sticky-bead argument, the skull is stiff below its lowest resonance, so it holds the cochlear walls in place while the tidal force pushes the fluid and ossicles relative to them. This drives the inertial mechanism of bone conduction (BC) hearing \citep{stenfelt2005}. As GW strain falls as $1/r$, there should be a distance within which a merger is audible (Figure~\ref{fig:map}).

\section{Model}

\textit{Signal.} For an equal-mass, non-spinning binary of total mass $M$ at distance $r$, viewed face-on, I use a phenomenological inspiral--merger--ringdown amplitude \citep{ajith2008}
\begin{equation}
|\tilde h(f)| = C \times
\begin{cases}
(f/f_{\rm merg})^{-7/6}, & f < f_{\rm merg},\\
(f/f_{\rm merg})^{-2/3}, & f_{\rm merg}\le f < f_{\rm ring},\\
w\,\mathcal{L}(f), & f_{\rm ring}\le f < f_{\rm cut},
\end{cases}\qquad
C=\left(\frac{5\eta}{24}\right)^{1/2}\frac{\pi^{-2/3}c}{r}\left(\frac{GM}{c^3}\right)^{5/6}f_{\rm merg}^{-7/6},
\label{eq:phenomA}
\end{equation}
with $\mathcal{L}(f)=(\sigma/2\pi)/[(f-f_{\rm ring})^2+\sigma^2/4]$ and $w=(\pi\sigma/2)(f_{\rm ring}/f_{\rm merg})^{-2/3}$. For equal masses ($\eta=1/4$), $(f_{\rm merg},f_{\rm ring},\sigma,f_{\rm cut})=(0.040,0.080,0.023,0.114)\,c^3/GM$. Time to merger, below $f_{\rm merg}$, is
\begin{equation}
\tau(f) = \frac{5}{256}\left(\frac{G\mathcal{M}_c}{c^3}\right)^{-5/3}(\pi f)^{-8/3},
\label{eq:tau}
\end{equation}
where $\mathcal{M}_c=0.435\,M$ is the chirp mass. Neutron-star binaries end at contact, $f_{\rm contact}=\pi^{-1}[GM/(2R)^3]^{1/2}$ for radius $R=12$\,km, which lies below $f_{\rm merg}$ for $M<4.1\,\Msun$.

\textit{Strain to cochlear vibration.} In orbit around a compact binary, the head falls freely and moves as a rigid body below the skull's lowest resonance at $f_s\approx1$\,kHz \citep{hakansson1994}. For a wave of frequency $f$ and peak strain $h$, the ossicles and inner-ear fluid (at $r_{\rm ear}\approx5$\,cm from the head's center of mass, with the ears' axis transverse to the wave) feel a tidal acceleration
\begin{equation}
    a_{\rm ear}\simeq\frac{\kappa}2|\ddot h|\,r_{\rm ear}=\frac{\kappa}2(2\pi f)^2 h\,r_{\rm ear}, \qquad
    \kappa=\frac{1}{1+(f/f_s)^2},
    \label{eq:aear}
\end{equation}
which stimulates BC hearing; the assumed roll-off $\kappa$ stands in for the skull's resonant modes above $f_s$. I compare $a_{\rm ear}$ with the root-mean-square BC cochlear acceleration threshold $a_{\rm th}(f)=F_{\rm th}(f)A(f)$, averaged over a factor of two in frequency, using the threshold force $F_{\rm th}$ \citepalias{iso389-3} and the cochlear acceleration per unit force $A$ \citep{prodanovic2021}. The threshold is $a_{\rm th}\approx2\times10^{-4}$\,m\,s$^{-2}$ from 0.4 to 4\,kHz. Setting the peak $a_{\rm ear}=\sqrt2\,a_{\rm th}$ gives the threshold strain
\begin{equation}
h_{\rm th} = \frac{2\sqrt2\,a_{\rm th}}{(2\pi f)^2\,r_{\rm ear}\,\kappa}.
\label{eq:hth}
\end{equation}

\textit{Auditory filters.} I model sound perception as overlapping auditory filters with center frequencies $f_i$ spaced 0.25\% apart from 20\,Hz to 12.5\,kHz and equivalent rectangular bandwidths ${\rm ERB}_i=24.7\,(4.37f_i/{\rm kHz}+1)$\,Hz \citep{glasberg1990}. The signal energy in each filter is
\begin{equation}
E_i = 2\int_{f_i-{\rm ERB}_i/2}^{f_i+{\rm ERB}_i/2}|\tilde h(f)|^2\,df.
\label{eq:energy}
\end{equation}
The time $T_i$ the signal spends in each filter is the sweep time ${\rm ERB}_i/\dot f$ from Eq.~(\ref{eq:tau}) or the ringing time $1/{\rm ERB}_i$, if longer. A tone carrying $E_i$ over $T_i$ has peak strain $h_i=(2E_i/T_i)^{1/2}$ with filter audibility when $h_i>h_{\rm th}(f_i)$. Short-duration sounds require more amplitude \citep{heil2017,jurado2020}. Below $T_0=0.3$\,s, I model this as an effective strain $h_{\mathrm{eff},i}=h_i\,(T_i/T_0)^{1/3}$.

\section{Results and discussion}

In Figure~\ref{fig:map}, at its observed 410\,Mpc, GW150914 falls about 14 orders of magnitude short. At 0.01\,au, it is audible for 0.03\,s as a click spanning 100--400\,Hz; GW170817 at the same distance is audible for 0.3\,s as a chirp rising to 1.5\,kHz.

GW150914 is audible to about 0.7\,au. Black-hole binaries of roughly 2--70\,$\Msun$ reach beyond 0.5\,au, with a broad plateau of 2--4\,au between about 5 and 45\,$\Msun$; heavier binaries (up to about 120\,$\Msun$) reach 0.1\,au through their low-pitched merger and ringdown. Because every merger delivers a similar strain rate (peak GW luminosity is independent of mass; \citealt{keitel2017}), distance versus mass follows the ear's frequency sensitivity. Neutron-star binaries ($<4.1\,\Msun$) touch before $f_{\rm merg}$, which truncates the highest-frequency part of the signal (dotted curve), so GW170817 is audible only to 0.9\,au, against 1.1\,au for black holes of the same mass. Lighter binaries have lengthier audible inspirals (see 0.1\,s and 1\,s contours). Above $\sim 1200\,\Msun$ the whole signal lies below 20\,Hz as infrasound.

Compact-binary mergers are therefore audible via BC (with survivable tides) out to an estimated few au as a click, or a rising chirp if closer. Because the signal's frequency scales as $1/M$, binaries below about 16\,$\Msun$ ring down above $f_s$, where the reach depends on resonances of the skull that $\kappa$ does not capture. The threshold is extrapolated below 125\,Hz for the heaviest binaries, and the short-sound scaling is assumed to carry over to bone conduction. The model also omits spins, inclination, and unequal masses. A helmet or cabin would add a second route, through enclosed air, that is not modeled here.

\begin{acknowledgments}
I used Claude (Anthropic) to review/edit text and draft the figure code. I checked all output and am responsible for the content. Figure~\ref{fig:map} script archived on Zenodo: \dataset[doi:10.5281/zenodo.24958498]{https://doi.org/10.5281/zenodo.24958498}.
\end{acknowledgments}

\software{NumPy, Matplotlib}

\bibliographystyle{aasjournalv7}
\bibliography{references}

\end{document}